\documentclass[a4paper,11pt]{article}
\usepackage{pos}
\renewcommand{\logo}{\relax}
\graphicspath{{figures/}}

\title{A straw tracker for the FCC-ee experiments}

\author*[a]{Can Suslu}
\onbehalf{on behalf of the straw tracker team}

\affiliation[a]{University of Michigan,\\
  450 Church St, Ann Arbor, MI 48109, USA}

\emailAdd{csuslu@umich.edu}

\abstract{%
We present the development of a thin-wall straw tracker for FCC-ee experiments, designed
to combine precise momentum measurements and particle identification with a low material
budget. The design achieves this with a long lever arm for momentum resolution and a high
hit count for pattern recognition, while cluster counting in a light gas provides particle
separation. We report simulation studies of the detector material, momentum resolution,
and cluster-counting performance, together with the development of fast, low-noise readout
electronics. Results from test-beam and cosmic-ray measurements are also presented, along
with progress towards the construction of a first straw-chamber prototype. These studies
demonstrate the potential of a straw tracker as a competitive option for an FCC-ee
experiment.}

\FullConference{The 33rd International Workshop on Deep Inelastic Scattering and Related Subjects (DIS2026)\\
4 - 8 May 2026\\
Bologna, Italy\\}

\begin{document}
\maketitle

\section{Introduction}

The FCC-ee, the first stage of the proposed Future Circular Collider (FCC) at CERN, will
collide electrons and positrons at centre-of-mass energies covering the $Z$ pole and the
$WW$, $ZH$, and $t\bar{t}$ production thresholds~\cite{fccfsr}. Its clean $e^+e^-$ environment enables
precision measurements but places stringent demands on tracking. At the $ZH$ threshold,
the Higgs boson can be studied independently of its decay mode using the mass recoiling
against the $\mu^+\mu^-$ pair from the $Z$ decay. The tracker contribution to the
recoil-mass resolution must remain below the irreducible $0.1$--$0.2\%$ beam-energy spread,
requiring $\sigma(p_T)/p_T\sim0.16\%$ at $p_T\sim45$~GeV, a factor of $5$--$10$ better
than in ATLAS and CMS~\cite{fcc_tracking}. Particle identification (PID) over the
$O(100~\mathrm{MeV})$--$O(40~\mathrm{GeV})$ momentum
range and $O(100)$ hits per track for pattern recognition and long-lived-particle
reconstruction are also required~\cite{fccdetectors}.

\section{Straw tracker proposal}

FCC-ee tracking concepts range from a full-silicon tracker, such as CLD~\cite{cld}, which
offers excellent spatial resolution but has a larger material budget and no gas-based PID,
to IDEA~\cite{idea}, built around a central drift chamber with silicon vertex and wrapper
layers. ALLEGRO is studying both silicon and gaseous main-tracker options, including a
thin-wall straw-tube tracker~\cite{strawproposal}. This option combines a lower material
budget than an all-silicon design, cluster-counting PID, and modular construction. For
ALLEGRO, it would fill the volume
between the vertex detector and wrapper, providing $\pi/K$ and $K/p$ separation and a long
lever arm for precise momentum measurements.

\begin{figure}[!b]
\centering
\includegraphics[width=0.45\textwidth]{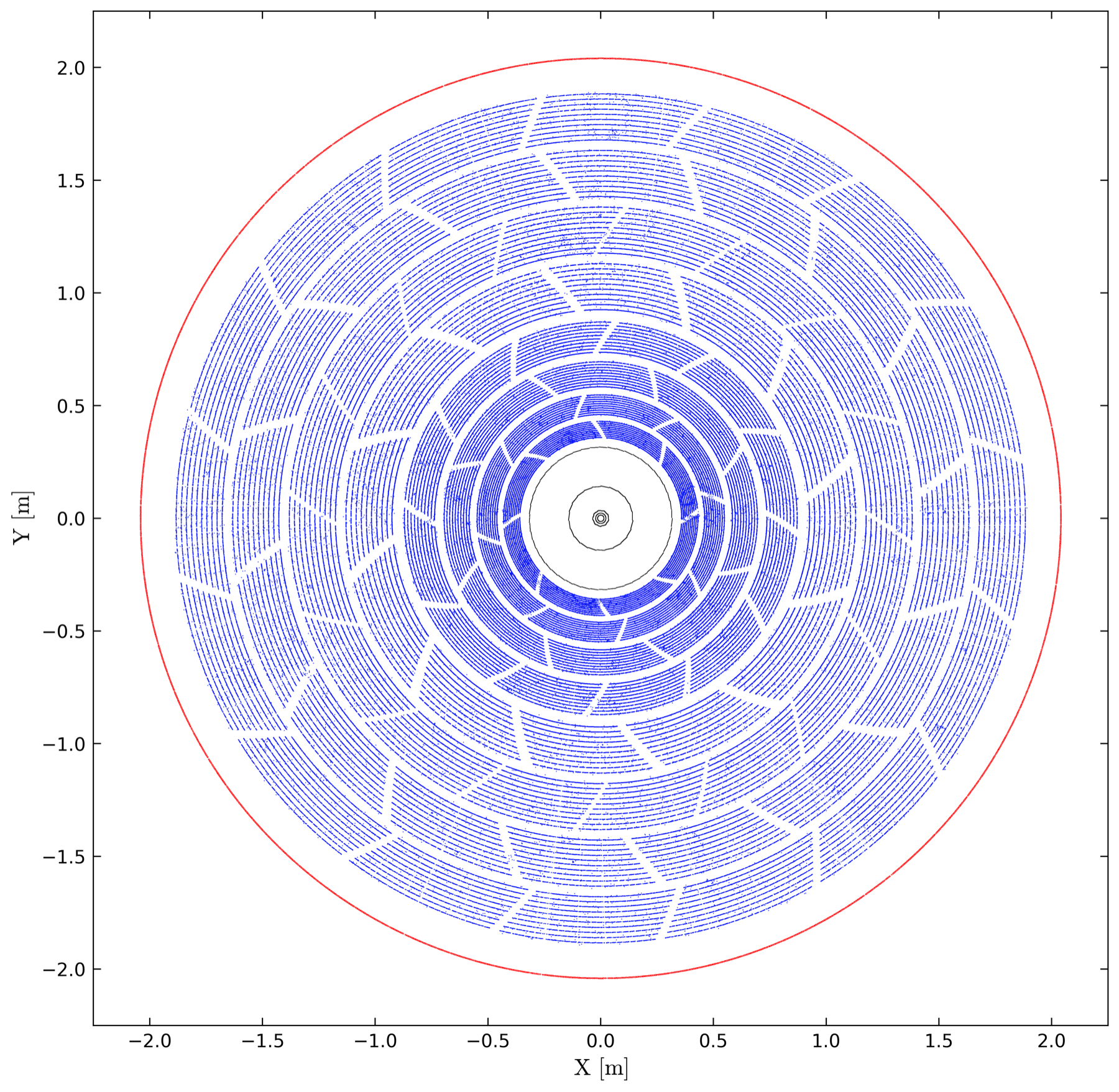}
\caption{Proposed benchmark eight-multilayer layout in the transverse plane, showing hits from
10\,000 muons at $p_T=20$~GeV. From the inside out: the vertex detector (innermost rings),
the eight straw multilayers, and the wrapper (outermost ring).}
\label{fig:tube_layout}
\end{figure}

The proposed benchmark layout comprises approximately $10^5$ straws arranged in eight
multilayers of ten layers each.
It spans $r\sim35$--190~cm between the vertex detector and wrapper, providing
a lever arm of $L_0\simeq155$~cm and approximately 80 hits per track
(figure~\ref{fig:tube_layout}). The straw radii increase from 0.4~cm in the innermost layers
to 1.25~cm in the outermost layers. Each straw has a 12~$\mu$m Mylar wall coated with
50~nm of aluminium, a 20~$\mu$m tungsten sense wire, and a helium-based gas mixture. The
barrel is segmented in $\phi$ into construction units of a few hundred straws and in $z$
into two halves with tubes approximately 2~m long.

\section{Geant4 simulations: material budget and momentum resolution}

\begin{figure}[htb]
\centering
\includegraphics[width=0.475\textwidth]{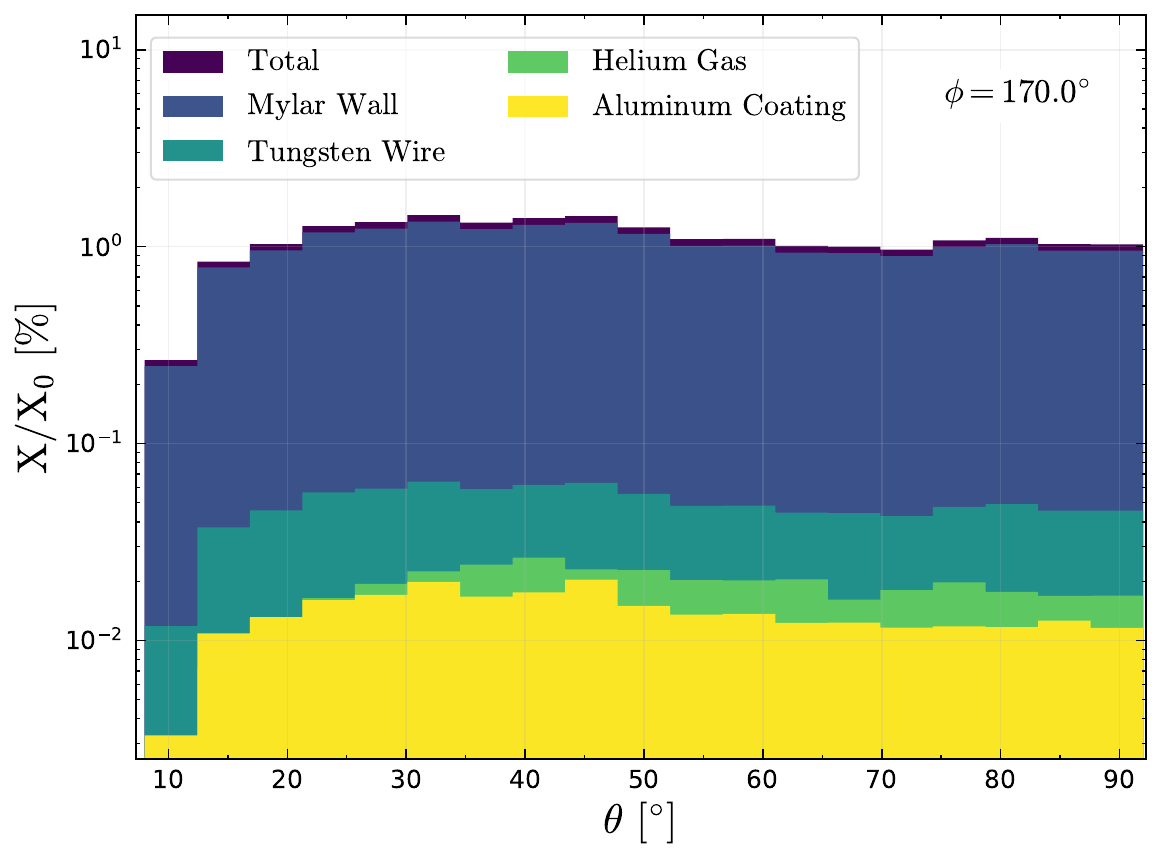}
\includegraphics[width=0.49\textwidth]{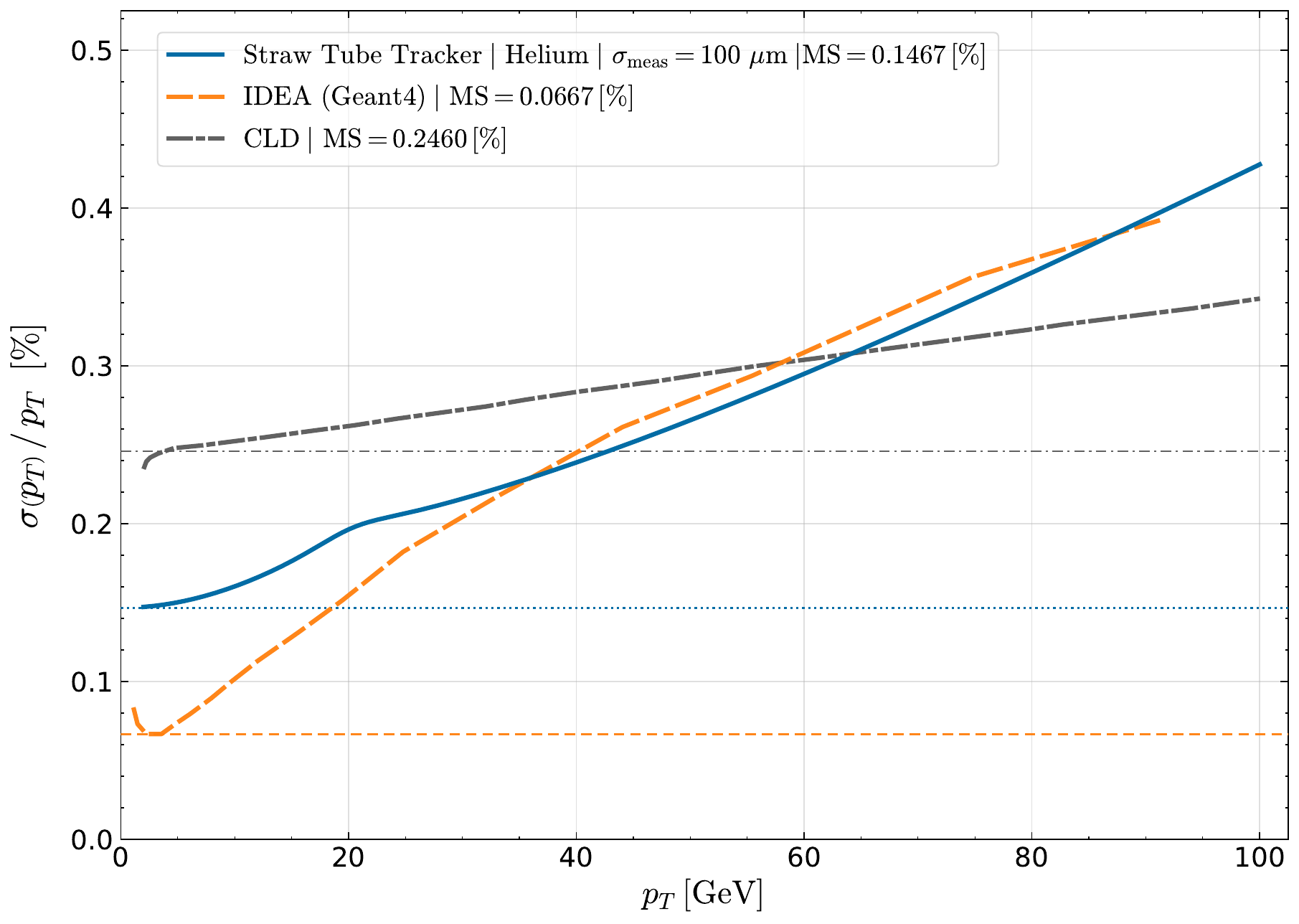}
\caption{Material budget versus polar angle, broken down by component (left), and momentum resolution for the helium straw tracker ($\sigma_\mathrm{meas}=100~\mu$m, solid), IDEA
(dashed), and CLD (dash-dotted) (right)~\cite{idea,cld}. The horizontal lines mark the
multiple-scattering plateau of each configuration.}
\label{fig:ptres}
\end{figure}

The detector geometry is implemented in DD4hep~\cite{dd4hep} and simulated in Geant4~\cite{geant4} using 
muons with $5<p_T<100$~GeV at $\theta=90^\circ$. One hit is assumed per vertex-detector layer, 
each smeared by 5~$\mu$m in $r$--$\phi$. Straw hits are smeared using a constant nominal resolution of 
$\sigma_\mathrm{meas}=100~\mu$m, while the wrapper resolution is $50/\sqrt{12}~\mu$m. The track $p_T$ is 
reconstructed with a sagitta-based circle fit, and its resolution is extracted from a Gaussian fit to the 
inverse-$p_T$ residual. The Mylar walls dominate the material budget, which totals
$X/X_0\simeq1.0\%$ at $\theta=90^\circ$ and $\simeq1.5\%$ at $30^\circ$
(figure~\ref{fig:ptres}, left). The tungsten wire, gas, and aluminium coating each contribute
less than $0.05\%$ at $90^\circ$. Air is included in the momentum-resolution simulation
but not in this material-budget breakdown.

The resolution is parameterised as
$\sigma(p_T)/p_T=\sqrt{\mathrm{MS}^2+(a\,p_T)^2}$, where MS is the multiple-scattering
plateau and $a\,p_T$ the measurement term. The nominal configuration gives
$\mathrm{MS}=0.147\%$ and $a=0.0039\%~\mathrm{GeV}^{-1}$, corresponding to
$\sigma(p_T)/p_T\simeq0.25\%$ at 45~GeV. Removing the straw material lowers MS to
$0.089\%$, while replacing helium with argon raises it to $0.184\%$. Increasing the Mylar
thickness from 12 to 30~$\mu$m raises MS to $0.207\%$ and degrades the resolution by
$20$--$40\%$ below 40~GeV. In contrast, varying $\sigma_\mathrm{meas}$ from 60 to
120~$\mu$m changes $a$ by less than 20\%. Moving the wrapper to $r\sim142$~cm degrades
both terms by a factor of $\sim1.3$, while reducing the number of layers lowers MS but
leaves $a$ nearly unchanged. Many layers are therefore motivated primarily by pattern
recognition and $dN/dx$.

IDEA performs best at low $p_T$ and CLD at high $p_T$, while the straw tracker is
competitive in between, including at the physics-relevant $p_T\simeq45$~GeV
(figure~\ref{fig:ptres}, right). All three remain above the $0.16\%$ benchmark,
motivating further optimisation and thin-wall development.

\section{Particle identification with cluster counting}

A $\pi/K$ separation above $3\sigma$ is necessary over momenta from
$O(100~\mathrm{MeV})$ to $O(40~\mathrm{GeV})$. At momenta around 10~GeV, the mean
energy loss per unit length,
$\mathrm{d}E/\mathrm{d}x$, differs by only $10$--$15\%$ between pions and kaons.
A resolution of approximately $2$--$3\%$ is therefore needed for reliable separation~\cite{idea,hilke}. 
Conventional $\mathrm{d}E/\mathrm{d}x$ measures the energy deposited per unit length and
uses a truncated mean to suppress the Landau tail from large fluctuations, which would
otherwise degrade particle separation. In contrast, $\mathrm{d}N/\mathrm{d}x$ counts primary ionisation
clusters, reducing sensitivity to secondary ionisation and approaching the Poisson limit,
$\sigma\simeq1/\sqrt{N_\mathrm{clusters}}$~\cite{clustercount}.

For argon, $n=120$ samples of thickness $\tau=1$~cm at a pressure $p=1$~bar give a
$\mathrm{d}E/\mathrm{d}x$ resolution of $4.5\%$, using the empirical parameterisation
$\sigma=0.41\,n^{-0.46}(\tau p)^{-0.32}$~\cite{hilke}. For cluster counting, approximately 13 primary clusters/cm
over a 1.4~m gas path and an 80\% cluster-finding efficiency give a resolution of $2.6\%$,
within the target range. Cluster-counting PID can help achieve the FCC-ee physics goals, for example by improving
strange-jet tagging in Higgs measurements~\cite{idea}.

\begin{figure}[htb]
\centering
\includegraphics[width=0.495\textwidth]{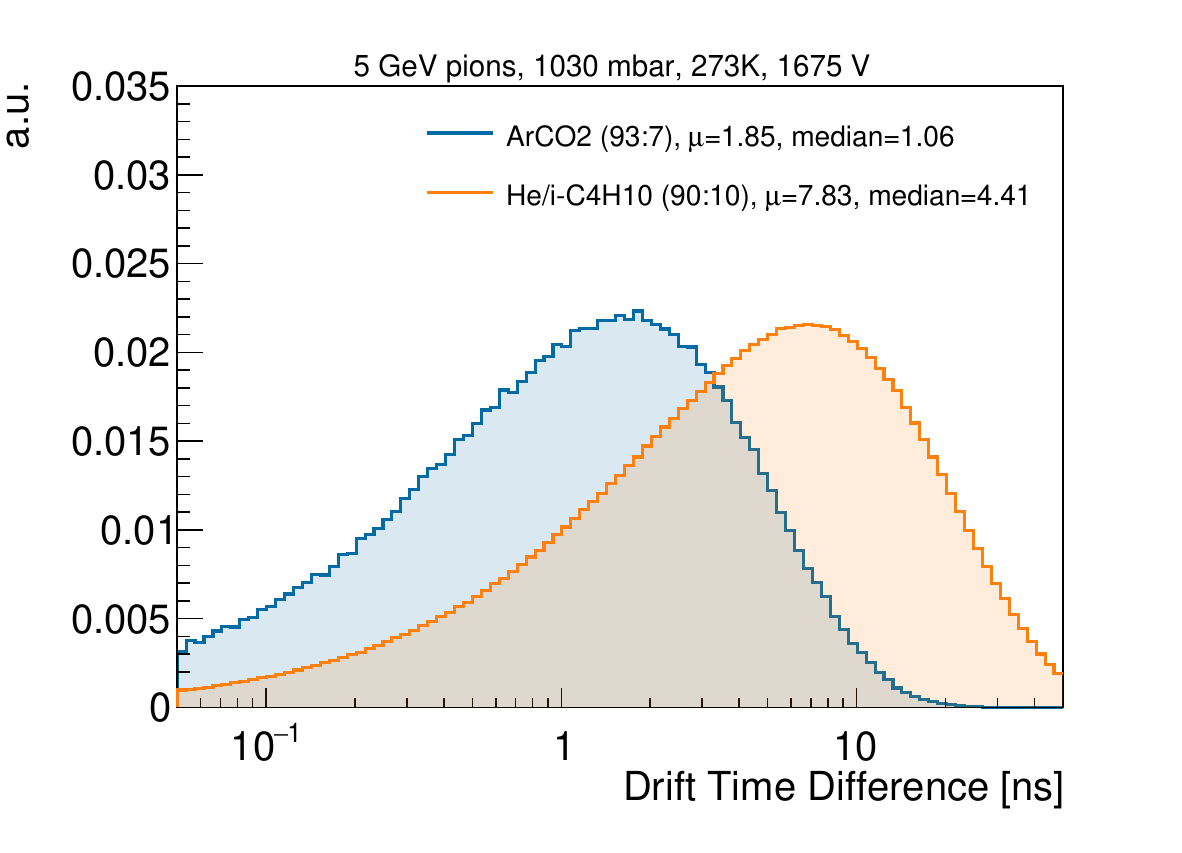}
\includegraphics[width=0.495\textwidth]{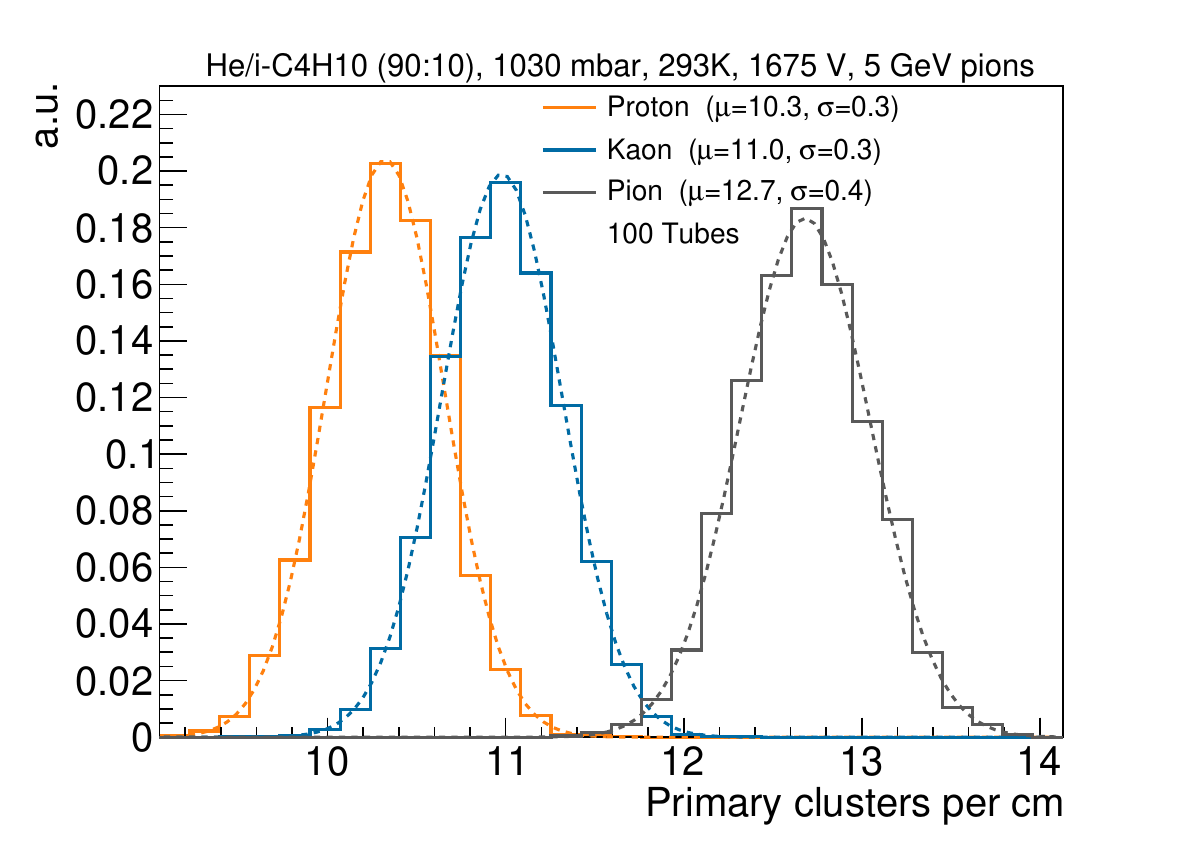}
\caption{Left: Drift-time difference between consecutive primary ionisation clusters in
He:i-C$_4$H$_{10}$ and Ar:CO$_2$ at 1~bar. Right: Normalised number of primary clusters
summed over 100 tubes for 5~GeV protons, kaons, and pions in He:i-C$_4$H$_{10}$ (90:10),
with the peaks ordered from left to right.}
\label{fig:pid}
\end{figure}

The Garfield++ simulation framework~\cite{garfield} is used to model the ionisation
produced as charged particles traverse the gas in the straw tubes.
\texttt{HEED}~\cite{heed} generates the primary ionisation clusters, while
\texttt{Magboltz}~\cite{magboltz} calculates the gas properties and electron transport for
He:i-C$_4$H$_{10}$ (90:10) and Ar:CO$_2$ (93:7).

The choice of gas affects how well individual ionisation clusters can be resolved. At
1~bar, He:i-C$_4$H$_{10}$ and Ar:CO$_2$ produce 10--20 and 40--50 primary clusters/cm,
respectively. The higher cluster density in Ar:CO$_2$ reduces the time separation between
neighbouring clusters, while secondary ionisation further complicates their identification.
Figure~\ref{fig:pid} (left) shows that consecutive
clusters generally have larger drift-time separations in He:i-C$_4$H$_{10}$, while approximately 
half of those in Ar:CO$_2$ are separated by less than 1~ns. A helium-based, or more generally light,
gas is therefore preferred, although the flammability of isobutane constrains the
operating pressure.

The front end must resolve small pulses separated by only a few nanoseconds. Increasing
the pulse-merging interval from 1 to 5~ns reduces the recovered cluster count by
approximately one third, motivating $\sim1$~GHz sampling. Since a single-electron signal
is approximately 1~fC or less at a gas gain of $10^5$, large amplification and noise
below 0.2~fC RMS are also required. A long path through the gas is needed to collect enough clusters for particle separation.
Figure~\ref{fig:pid} (right) shows that the cluster counts summed over 100 tubes separate
pions and kaons at 5~GeV. Fast and efficient online algorithms are required to identify
the primary clusters~\cite{clustercount}.

\begin{figure}[htb]
\centering
\includegraphics[width=0.75\textwidth]{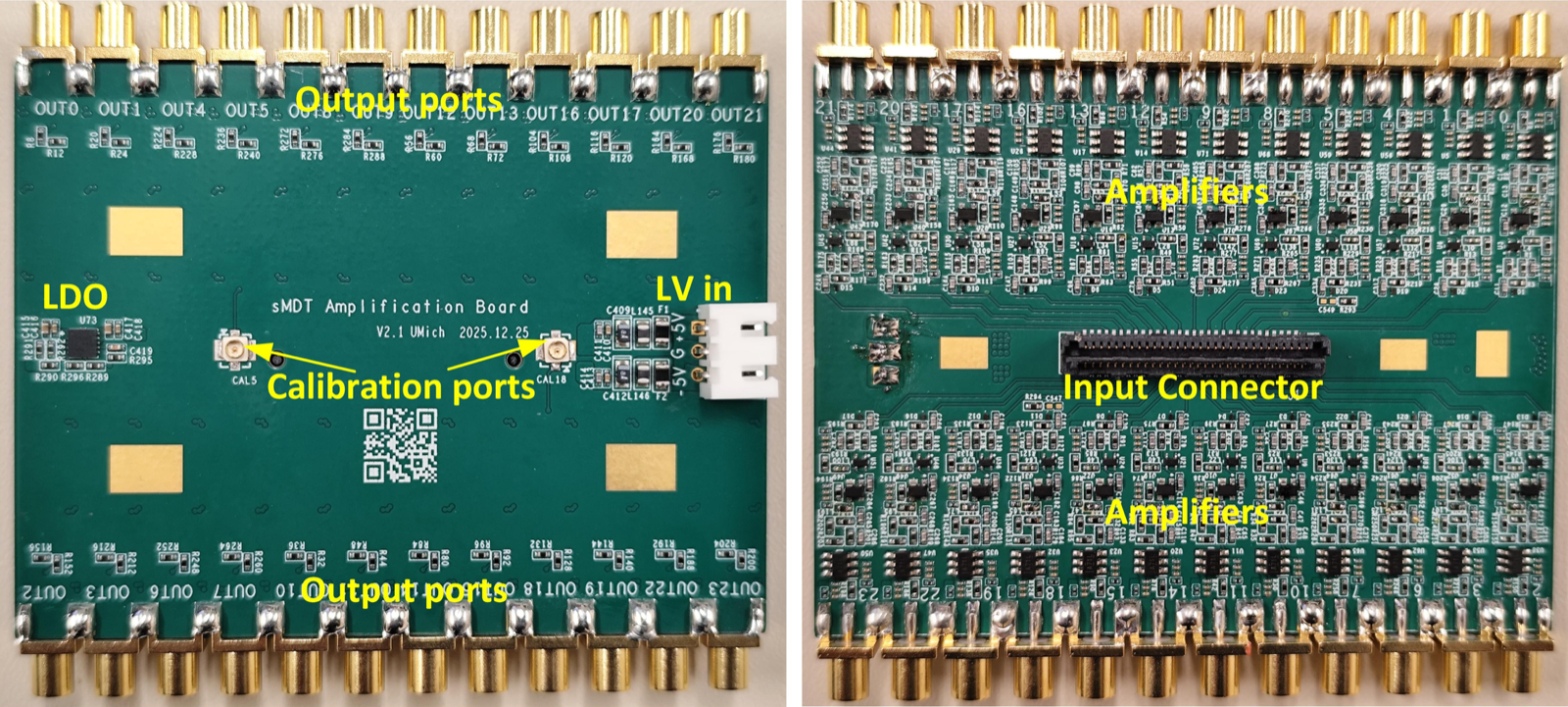}
\caption{Front (left) and rear (right) views of the new 24-channel preamplifier
board~\cite{preamp}.}
\label{fig:preamp}
\end{figure}

To meet these front-end requirements, a new 24-channel preamplifier board has been
developed~\cite{preamp} (figure~\ref{fig:preamp}). It provides three-stage amplification with pole-zero
cancellation and is read out using DRS4 waveform digitisers. The board achieves a charge
gain of 21~mV/fC, an integral non-linearity of 0.007 over 0--65~fC, and a rise time of
0.65~ns. Its on-chamber noise is 3~mV RMS, corresponding to 0.14~fC and approximately
half that of the previous board.

\section{Test-beam and cosmic-ray measurements}

Two test-beam programmes have been conducted to evaluate a straw-tube prototype and study
cluster-counting performance. During the first programme, a straw chamber built by JINR
was tested with 150~GeV muons at the CERN H4 beamline in 2024 and 2025. The 9.78~mm-diameter straws 
had 36~$\mu$m thick walls and were operated with Ar:CO$_2$ (70:30) at 1~bar. Both campaigns gave consistent
single-tube spatial resolutions and efficiencies~\cite{testbeam}.

The second programme comprised test-beam campaigns at the T9 beamline of CERN in November 2025 and March 2026, focusing on
cluster counting with four sMDT chambers~\cite{smdt} operated with 
He:i-C$_4$H$_{10}$ (90:10) at pressures up to 1.2~bar. Two chambers used ATLAS
electronics, while two used the preamplifier board and waveform digitisers. The beam
provided mixed hadrons at 1 to 10~GeV and electrons at 1 and 2~GeV, with particle
types tagged by a Cherenkov counter. The November test-beam campaign used a preamplifier board
with $\sim7$~mV noise, while the March test-beam campaign used the new board described above, with
$\sim3$~mV noise. Clusters are identified by requiring a pulse above three times the baseline
noise, a second-derivative threshold, and consistency with the fitted drift-time window.

\begin{figure}[htb]
\centering
\includegraphics[width=0.63\textwidth]{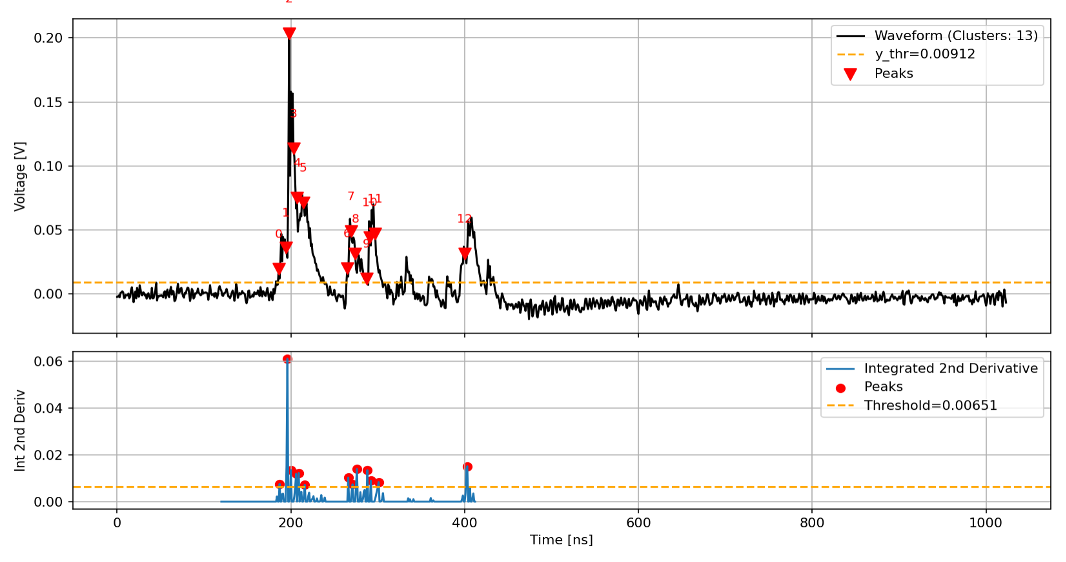}\hfill
\includegraphics[width=0.35\textwidth]{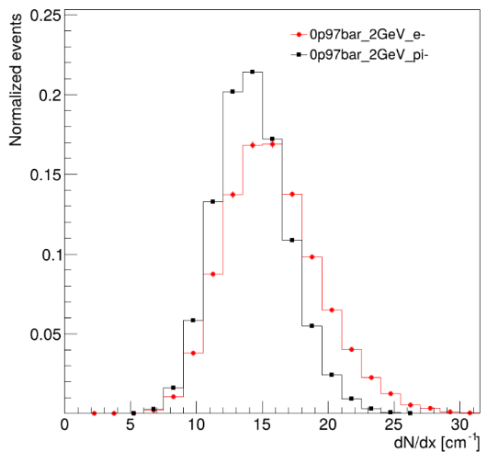}
\caption{Example waveform with identified clusters (left) and measured
$\mathrm{d}N/\mathrm{d}x$ distributions for electrons and pions at 2~GeV and 1~bar
(right).}
\label{fig:tb}
\end{figure}

Figure~\ref{fig:tb} shows an example waveform with identified clusters (left) and the
measured $\mathrm{d}N/\mathrm{d}x$ distributions for electrons and pions at 2~GeV and
1~bar (right). At 1~bar, the mean cluster densities are 15.0 and 13.9~cm$^{-1}$ in
data, compared with 15.4 and 12.3~cm$^{-1}$ from Garfield++. At 1.2~bar, the
corresponding values are 16.0 and 15.2~cm$^{-1}$ in data and 18.7 and
15.2~cm$^{-1}$ in simulation. The cluster densities agree within approximately 15\%,
but the measured electron--pion difference is smaller than predicted and does not
increase with pressure. Combining multiple tubes gives
$S=|\mu_1-\mu_2|/\sqrt{(\sigma_1^2+\sigma_2^2)/2}=0.37$, 0.39, and 0.54 for 2, 4,
and 8 tubes, respectively. The improvement from 2 to 8 tubes is a factor of 1.5,
below the factor of 2 expected for independent measurements.

At the University of Michigan, two sMDT chambers are operated with
He:i-C$_4$H$_{10}$ (90:10) at 0.98 to 2~bar to determine the pressure-dependent
$r$--$t$ relations, with the operating voltage adjusted to maintain a comparable gas gain.
A further eight tubes use the preamplifier and DRS4 readout. In parallel, a prototype of 
24 straws, each 50~cm long, is being built with modified sMDT end plugs, new support and grounding structures,
and dedicated wiring and gas systems. It will test construction methods for longer
chambers and support subsequent performance studies.

\section{Summary}

The proposed 80-layer straw tracker combines a material budget of
$X/X_0\simeq1.0\%$ at $\theta=90^\circ$ with competitive momentum resolution at the
physics-relevant $p_T\simeq45$~GeV. Garfield++ studies indicate that the target
$\mathrm{d}N/\mathrm{d}x$ resolution of $2$--$3\%$ can be reached through cluster
counting in a helium mixture with $\sim1$~GHz sampling and noise
below 0.2~fC. The new preamplifier and DRS4 readout satisfy these front-end requirements
and have been used in beam tests. The first measurements reproduce the simulated cluster
densities within approximately 15\%. The next steps are to understand this difference, complete the
cosmic-ray analysis, and construct the first 24-straw prototype.

\acknowledgments

This work is carried out within the DRD1 WP3 project ``Straw and drift tube development
for future collider experiments''~\cite{drd1}, coordinated by J.~Zhu (Michigan) and
O.~Kortner (MPP). The author thanks the straw tracker team and the CERN East and North
Area teams for test-beam support.
This work was supported in part by the Office of Science of the U.S. Department of Energy.

\end{document}